\documentclass[11pt]{article}
\usepackage{amsmath,amssymb}
\usepackage{cite}
\usepackage[safe]{tipa}
\usepackage[margin=1in]{geometry}
\usepackage{graphicx}
\usepackage{hyperref}
\newcommand{\GPR}{G$\parallel$R}
\newcommand{\ie}{\text{\textschwa}}
\newcommand{\diff}{\mathrm d}
\title{Dynamical black hole entropy in Einstein gravity}
\author{Tomi S. Koivisto\\[2pt]
{\small Laboratory of Theoretical Physics, Institute of Physics, University of Tartu,}\\
{\small W.\ Ostwaldi 1, 50411 Tartu, Estonia}\\[2pt]
{\small National Institute of Chemical Physics and Biophysics,}\\
{\small R\"avala pst.\ 10, 10143 Tallinn, Estonia}}
\date{}
\begin{document}
\maketitle

\begin{abstract}
In Einstein gravity with a physical reference frame, the energy registered on a surface depends on the frame's clocks and rods. The entropy, however, is the frame-invariant charge of local boosts, proportional to the area. The boost angle per unit time of the frame's clock gives the temperature. The first law for the same entropy therefore takes different forms in different frames. Given a cut of a dynamical horizon and an earlier reference surface, the largest entropy that the data and the null energy condition allow grows with the focusing by matter and shear, and obeys an exact Clausius relation. In the spherical collapse of null dust it is a quarter of the area of the apparent horizon. In an extreme-mass-ratio merger, the generators that join the event horizon carry no entropy until they are focused.
\end{abstract}

\section{Introduction}

The entropy $S=A/4G$ of a black hole with horizon area $A$ is well established in equilibrium \cite{Bekenstein:1973ur,Hawking:1975vcx,Gibbons:1976ue,Wald:1993nt}, but its extension to dynamical settings remains under active investigation \cite{Wald:2025,Hollands:2024vbe,Visser:2024pwz,RignonBret:2023fjq,Shajiee:2026,Shajiee:2026b,Chakraborty:2026,Furugori:2025,Jia:2025,Kong:2024,Ciambelli:2023mir,Nomura:2018aus,Engelhardt:2018kcs,Bousso:2018fou}. The area of the event horizon never decreases under the null energy condition \cite{Hawking:1971tu}, yet it anticipates the matter and radiation that will cross the horizon \cite{Wald:2025}. The apparent horizon responds locally but depends on the slicing of spacetime. Several recent proposals for dynamical entropy agree to first order in perturbations about equilibrium \cite{Hollands:2024vbe,Visser:2024pwz,RignonBret:2023fjq,Shajiee:2026,Shajiee:2026b}. Beyond this order, entropy can change on a null hypersurface even in the absence of matter and shear \cite{Chakraborty:2026}. Here we approach the problem from the perspective of physical reference frames.

In the frame formulation of Einstein gravity \cite{BeltranJimenez:2019esp}, dubbed General Parallel Relativity (\GPR) \cite{AguiarGomes:2023,Koivisto:2026gpr}, a reference frame is a physical field, a general-linear coframe $e^a{}_\mu$ independent of the metric $g_{\mu\nu}$. The first-order action for the two fields \cite{BeltranJimenez:2019gtq} gives, by Noether's theorems \cite{BeltranJimenez:2021noether}, the gravitational field strength $F_a{}^{\mu\nu}$ \cite{Koivisto:2022nar}. Its field equation takes the form of a Gauss law,
\begin{equation}\label{eq:field}
\mathring\nabla_\nu F_a{}^{\nu\mu}=T_a{}^\mu+t_a{}^\mu\,,
\end{equation}
where $T_a{}^\mu$ is the energy--momentum current of matter and $t_a{}^\mu$ is the canonical energy--momentum current of the frame. The principle of relativity distinguishes the canonical frames by $t_a{}^\mu=0$ \cite{BeltranJimenez:2019bnx}. They generalise the energetic properties of the inertial frames of special relativity, but their observers need not fall freely. In every frame, the flux of the field strength through a surface gives the energy and momentum registered there. The Brown--York, Misner--Sharp and ADM energies are each registered by a particular frame \cite{Koivisto:2026frames}.

The frame specifies not only the motion of the observers but also the rates of their clocks and the scales and angles of their rods. The energy registered on a surface depends on these choices. The entropy does not. Of the surface charges of the local general-linear transformations of the frame, only that of boosts in the normal plane is nonvanishing \cite{Koivisto:2026grg} and proportional to the area in every frame. Its conjugate is the boost angle, whose Euclidean period fixes the entropy to $A/4G$. The angle of the boost--area edge mode \cite{Donnelly:2016auv,Carlip:1993sa} is not an additional degree of freedom in \GPR\ but a boundary value of the reference frame, which realises the interpretation of edge modes as dynamical reference frames \cite{Carrozza:2021gju,Carrozza:2022xut}. The boundary term supplied by the frame gives the Euclidean action of a black hole without subtraction \cite{BeltranJimenez:2024}.

In \GPR\ a dynamical entropy can be defined as an inference from the data available to an observer. The boost charge of a cut of the horizon and its rate of change along the generators determine the area density $s^2$ and its derivative along each generator. Given also the affine position $v=0$ of a reference surface, the largest entropy compatible with these data and the null energy condition is
\begin{equation}\label{eq:S2intro}
S_2=\frac1{4G}\oint [p]_+^2\,\diff^2\Omega\,,\qquad p=s-v\,s'\,,
\end{equation}
where $p$ is the value at $v=0$ of the tangent to $s$ at the cut, and $[p]_+=\max(p,0)$. This supremum and its second law were derived in Ref.~\cite{Koivisto:2026second} in the context of an observer's causal domain. Here we take this supremum as an entropy of a dynamical black hole and derive its thermodynamics from the physical reference frame. Section~\ref{sec:boost} obtains the area from the boost charge and the temperature from the clock of the frame. Section~\ref{sec:cut} defines $S_2$ and derives its second law and Clausius relation. Section~\ref{sec:bh} shows that in the spherical collapse of null dust $S_2$ is a quarter of the area of the apparent horizon, and that in an extreme-mass-ratio merger the generators that join the event horizon carry no $S_2$ until they are focused. Section~\ref{sec:firstlaw} interprets the first law in different frames. Section~\ref{sec:disc} concludes.

\section{The area as the boost charge}\label{sec:boost}

We introduce the frame and its action, and show that the corner term of the symplectic form pairs the boost angle with the area. We then obtain the temperature from the clock of the frame.

\subsection{Frame, action and corner}

The coframe $e^a{}_\mu$ is general-linear, so its legs can change length and angle as well as rotate. With $\ie_a{}^\alpha$ the dual frame and $\mathring\Gamma$ the Levi-Civita connection, it defines the distortion \cite{Koivisto:2026gpr}
\begin{equation}
X^\alpha{}_{\mu\nu}=\ie_a{}^\alpha\partial_\mu e^a{}_\nu-\mathring\Gamma^\alpha{}_{\mu\nu}\,,\qquad X^\mu=X^{[\mu}{}_\alpha{}^{\alpha]}\,.
\end{equation}
The distortion contains both the gravitational and the inertial forces of the frame. The Lagrangian $\kappa\sqrt{-g}\,Q$, with $\kappa=1/8\pi G$, is quadratic in $X$ and first order \cite{BeltranJimenez:2019gtq}, and $Q$ obeys
\begin{equation}\label{eq:identity}
\sqrt{-g}\,Q=-\tfrac12\sqrt{-g}\,\mathring R-\partial_\mu\big(\sqrt{-g}\,X^\mu\big)\,.
\end{equation}
The metric equations are Einstein's. The frame enters the action only through the divergence, and thereby determines the charges. A canonical frame is defined, for any metric, by
\begin{equation}\label{eq:canonical}
\mathring\nabla_\nu F_a{}^{\nu\mu}=\kappa\,\mathring G^\mu{}_\nu \ie_a{}^\nu\,,\qquad
F_a{}^{\mu\nu}=-\kappa\,\ie_a{}^\alpha\big(X^{[\mu}{}_\alpha{}^{\nu]}+2\delta_\alpha^{[\mu}X^{\nu]}\big)\,,
\end{equation}
with $\mathring G^\mu{}_\nu$ the Einstein tensor. By Einstein's equations this is the Gauss law \eqref{eq:field} with $t_a{}^\mu=0$, in which only matter feeds the flux \cite{BeltranJimenez:2019bnx}. A constant $GL(4)$ transformation preserves the canonical frames and transforms the energy and momentum as a covector.

The symplectic potential of the first-order Lagrangian is algebraic in the variations. For any metric, frame and variation \cite{Koivisto:2026grg},
\begin{equation}\label{eq:corner}
\Theta^\rho=\Theta^\rho_{\rm EH}-\kappa\,\delta\big(\sqrt{-g}\,X^\rho\big)+\partial_\alpha Y^{\rho\alpha}\,,\qquad Y^{\rho\alpha}=\kappa\sqrt{-g}\,\varpi^{[\rho\alpha]}\,,
\end{equation}
with $\varpi^\mu{}_\nu=\ie_a{}^\mu\delta e^a{}_\nu$ and $\Theta_{\rm EH}$ the Einstein--Hilbert potential. Changes of frame within the bulk do not enter the symplectic form $\omega$, but where the frame meets a boundary $B$, its variation contributes a corner term,
\begin{equation}\label{eq:omega}
\omega=\omega_{\rm EH}+\oint_B\delta Y\,,
\end{equation}
with $\omega_{\rm EH}$ the Einstein--Hilbert symplectic form (see, e.g., Ref.~\cite{Harlow:2019yfa}).

\subsection{The boost--area pair}

The boost in the normal plane of $B$ is generated by its binormal $\epsilon^\mu{}_\nu$ \cite{Koivisto:2026grg}. A boost by an infinitesimal angle $\delta\vartheta$ acts on the frame as $\delta e^a{}_\nu=\delta\vartheta\,e^a{}_\mu\epsilon^\mu{}_\nu$, so that $\varpi^\mu{}_\nu=\delta\vartheta\,\epsilon^\mu{}_\nu$ and the frame drops out of $Y$. On $B$ the corner term $Y$ is then $\kappa\,\delta\vartheta$ times the area density, whatever the clocks and rods of the frame. Boosts acting away from $B$ do not contribute, and on $B$ the boost angle is paired with the area density,
\begin{equation}\label{eq:pair}
\oint_B\delta Y=\oint_B\delta\vartheta\wedge\delta(\kappa\, s^2)\,,\qquad \{\vartheta,K\}=1\,,\qquad K=\kappa A(B)\,,
\end{equation}
with $s^2$ the area density per unit solid angle. The bracket refers to a boost by the same angle over all of $B$. For an angle that varies over $B$ it holds at each point of $B$, with $K$ replaced by the charge per unit solid angle, $\mathcal K=\kappa s^2$. The frame field thus gives the boost edge mode of Donnelly and Freidel \cite{Donnelly:2016auv} as the area--opening angle pair of Carlip and Teitelboim \cite{Carlip:1993sa}. At a bifurcation surface the Euclidean boost angle has the period $2\pi$, since the geometry is regular there, and the entropy is \cite{Gomes:2022vrc,BeltranJimenez:2024}
\begin{equation}\label{eq:replica}
S=2\pi K=\frac{A(B)}{4G}
\end{equation}
in every frame.

\subsection{Temperature from the frame}\label{sec:temperature}

The boost charge generates a geometric flow. The Minkowski vacuum, restricted to a Rindler wedge, is thermal with respect to this flow, and the period $2\pi$ is the inverse temperature \cite{Bisognano:1976za}. This suggests a statistical interpretation of the identification \eqref{eq:replica}.

The clock of a frame determines the temperature in its own units. The flow advances the boost angle $\vartheta$ at unit rate. In one unit of clock time an observer moves along the time leg $\ie_0{}^\mu$, and the angle advances by $\ie_0{}^\mu\partial_\mu\vartheta$. The temperature is therefore
\begin{equation}\label{eq:Tframe}
T=\frac{1}{2\pi}\,\ie_0{}^\mu\partial_\mu\vartheta=\frac{N\cosh\chi}{2\pi\rho}\,,
\end{equation}
where $N$ is the rate of the clock, $\rho$ the proper distance from $B$ and $\chi$ the rapidity of the observer relative to those at constant $\rho$. The second equality holds near $B$, where the normal plane is flat. For an ideal clock at constant $\rho$ this is the Unruh temperature $1/2\pi\rho$ \cite{Unruh:1976db}. The period $2\pi$ is a property of the geometry at $B$, and the rate a property of the frame. The temperature is thus relative to the frame, while the entropy is not. Section~\ref{sec:clausius} extends the temperature to dynamical horizons, and Sec.~\ref{sec:firstlaw} relates it to the energy registered by a frame.

\section{Entropy from a cut}\label{sec:cut}

We specify the data on a cut of a horizon and derive $S_2$ as a quarter of the largest area of an earlier cut compatible with the data. We then show that $S_2$ cannot decrease and that it obeys a Clausius relation. From here on we set $G=1$.

\subsection{The inference problem}\label{sec:data}

We call a spacelike cross-section of a horizon a cut. In equilibrium, every cut $C$ of a Killing horizon has the same area as its bifurcation surface $B$, which carries the entropy $A(B)/4$ of Sec.~\ref{sec:boost}. Away from equilibrium the area depends on the cut. Given the data on a cut $C$, an observer has to infer the area of an earlier cut $B$, which takes the place of the bifurcation surface. The data do not determine this area, but they bound it.

Let $v$ be an affine parameter along the generators of a null hypersurface $\mathcal N$, with tangent $\ell=\partial_v$, and let a prime denote $\partial_v$. The Raychaudhuri equation for the area density $s^2$ is
\begin{equation}\label{eq:ray}
s''=-\Phi\,s\,,\qquad \Phi=\tfrac12\sigma^2+4\pi T_{\ell\ell}\,,\qquad \sigma^2=\sigma_{ab}\sigma^{ab}\,.
\end{equation}
It is the statement that gravity focuses light, by matter and by gravitational radiation, which enters through the shear $\sigma_{ab}$. Under the null energy condition $T_{\ell\ell}\ge0$, $\Phi\ge0$, so $s$ is concave until a caustic and linear where $\Phi=0$.

The observer measures on $C$ the boost charge and its rate of change along the generators, which give $s$ and $s'$ (Sec.~\ref{sec:boost}). The region beyond $C$ is also known. The history between $B$ and $C$, the matter and the gravitational radiation that crossed $\mathcal N[B,C]$, is left free, because entropy is a function of the state and not of its preparation. The inference also requires the affine distance of $C$ from $B$, which we place at $v=0$. The unit of $v$ does not matter, but the position of $B$ does. In a causal diamond $B$ is the bifurcation surface of the diamond \cite{Koivisto:2026second}, and in the collapse of Sec.~\ref{sec:collapse} its position can be inferred from the geometry of the cut. An alternative, in which the position of $B$ varies with the history, is discussed in Sec.~\ref{sec:disc}.

\subsection{The supremum}

\begin{figure}[t]
\centering
\includegraphics[width=0.6\textwidth]{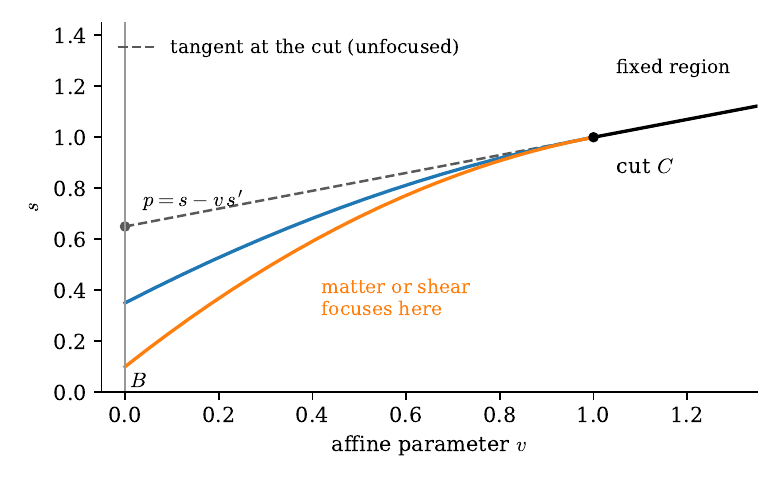}
\caption{The function $s$ along a generator of the horizon. The data $(s,s')$ at the cut $C$ and the region beyond it are fixed. Focusing makes $s$ concave in every history, so it lies below the tangent at the cut, and the area density at $B$ is at most $p^2$.}\label{fig:tangent}
\end{figure}

A concave function lies below each of its tangents. The tangent to $s$ at the cut,
\begin{equation}
s_t(u)=p+s'u\,,\qquad p=s-vs'\,,
\end{equation}
gives $s$ in the history with the same data and no focusing. Here $s$, $s'$ and $v$ are the values at the cut and $u$ runs along the generator, so that the tangent reaches $B$ at $u=0$ with $s_t(0)=p$. Every history that agrees with the data and obeys the null energy condition has $s(0)\le p$ on each generator that reaches $B$ (Fig.~\ref{fig:tangent}). Integrated over the generators, this gives Eq.~\eqref{eq:S2intro} as the supremum
\begin{equation}\label{eq:sup}
S_2=\frac14\oint [p]_+^2\,\diff^2\Omega=\sup\Big\{\frac{A(B)}{4}:\ T_{\ell\ell}\ge0\ \text{on}\ \mathcal N[B,C],\ \text{data beyond }C\text{ fixed}\Big\}\,,
\end{equation}
where a generator with $p<0$ reaches a caustic before $B$ and does not contribute. The bound is attained on $\mathcal N[B,C]$, since there the shear is free data and Eq.~\eqref{eq:ray} is the only constraint on $s$. The history without shear and matter between $B$ and $C$ is therefore admissible on all generators at once.\footnote{If the fixed region has shear at the cut, the shear of this history jumps there. Such a jump is an impulsive gravitational wave, for which solutions exist \cite{Luk:2012hi}.}

Since $A(B)/4$ is $2\pi$ times the boost charge, Eq.~\eqref{eq:replica}, $S_2$ is $2\pi$ times the largest boost charge at $B$ that the data on $C$ allow. It is an inference in the sense of Jaynes \cite{Jaynes:1957zza}, the largest entropy compatible with the known data. $S_2$ is also the only local functional of $(s,s',v)$ that is constant on unfocused histories, equals $A(B)/4$ at $v=0$ \cite{Koivisto:2026second} and vanishes on generators that do not reach $B$.

\subsection{The second law}\label{sec:second}

By Eq.~\eqref{eq:ray}, $p'=-vs''=v\,\Phi\,s$, so that
\begin{equation}\label{eq:second}
\frac{\diff S_2}{\diff v}=\frac12\oint v\,[p]_+\,\Phi\,s\;\diff^2\Omega\;\ge0
\end{equation}
for $v>0$ and before a caustic, for any shear and any matter obeying the null energy condition. A later cut allows every history that an earlier one allowed, so the largest area of $B$ cannot decrease. The inference at the later cut uses the data on that cut alone. On a given horizon the law holds cut by cut and requires no knowledge of the later evolution of the generators. On a fixed set of generators, $S_2$ grows only with the focusing by matter and shear. Generators that join the horizon can only add to it.

Hollands, Wald and Zhang defined a dynamical entropy that obeys the first law to first order in perturbations about a stationary black hole. In Einstein gravity it is the area minus $v$ times its rate of change, $S_{\rm HWZ}=(1-v\partial_v)A/4=\frac14\oint(s^2-2vss')\,\diff^2\Omega$ \cite{Hollands:2024vbe}. Hence, where $p>0$ on every generator,
\begin{equation}\label{eq:hwz}
S_2=S_{\rm HWZ}+\frac14\oint v^2s'^2\,\diff^2\Omega\,.
\end{equation}
Equation~\eqref{eq:hwz} holds on any null hypersurface, without a stationary background. Its last term is interpreted in the membrane paradigm in Sec.~\ref{sec:membrane}. $S_2$ and $S_{\rm HWZ}$ agree to first order in perturbations of a Killing horizon, where $s'$ is of first order. To this order $S_{\rm HWZ}$ is a quarter of the area of an apparent horizon \cite{Hollands:2024vbe,Visser:2024pwz,Furugori:2025,Jia:2025}. Beyond perturbation theory, Ciambelli, Freidel and Leigh obtained a monotonic boost charge on a null hypersurface with a dressing time that depends on the history along the generators \cite{Ciambelli:2023mir}, whereas $S_2$ depends only on the data on the cut.

\subsection{Clausius relation}\label{sec:clausius}

Since $\Phi=4\pi\,(T_{\ell\ell}+\sigma^2/8\pi)$, the second law \eqref{eq:second} is, where $p>0$,
\begin{equation}\label{eq:clausiusflux}
\frac{\diff S_2}{\diff v}=\oint\frac{2\pi\,v\,p}{s}\Big(T_{\ell\ell}+\frac{\sigma^2}{8\pi}\Big)s^2\,\diff^2\Omega\,.
\end{equation}
The sum in parentheses, multiplied by $s^2$, is the energy that crosses the cut per unit affine time and solid angle, carried by matter and by the shear of the horizon \cite{Jacobson:1995ab,Eling:2006aw}. We identify this energy flux with heat. Consider a frame whose time leg lies along the generators at the cut, $\ie_0=f\,\ell$, and whose transverse rods lie along the cut. Per unit solid angle it registers the energy $\mathcal E=-fss'/4\pi$. In the history without focusing, which has the same $s$ and $s'$ at the cut, $s'=(s-p)/v$ and
\begin{equation}\label{eq:EK}
\mathcal E=\frac{fs}{4\pi v}\,(p-s)\,,\qquad \mathcal K=\frac{p^2}{8\pi}\,.
\end{equation}
The boost angle is conjugate to the boost charge $\mathcal K$ at $B$.\footnote{We vary $p$, $s$ and $v$ within the histories without matter and shear between $B$ and $C$, with the generators held fixed. The symplectic form \eqref{eq:omega} then reduces to $\delta\vartheta\wedge\delta\mathcal K-\delta\ln v\wedge\delta(s^2/8\pi)$ on each generator, with $\vartheta=\ln v+s/p$ up to a constant. $\mathcal E$ is the Hamiltonian of the displacement along the time leg \cite{Koivisto:2026grg} if $f\propto1/s$, and for any $f$ if $s$ is held fixed. The heat changes $s'$ but not $s$.} Along the time leg it therefore advances at the rate at which $\mathcal E$ changes with $\mathcal K$,
\begin{equation}\label{eq:rate}
\ie_0{}^\mu\partial_\mu\vartheta=\frac{\partial\mathcal E}{\partial\mathcal K}=\frac fv\,\frac sp\,.
\end{equation}
With the cut held fixed, the heat $\delta Q$ that crosses it per unit solid angle is the change of $\mathcal E$, which is $f$ times the energy flux. Equation~\eqref{eq:clausiusflux} then reads
\begin{equation}\label{eq:clausius}
\diff S_2=\oint\frac{\delta Q}{T}\,\diff^2\Omega\,,\qquad T=\frac{1}{2\pi}\,\ie_0{}^\mu\partial_\mu\vartheta\qquad\text{on each generator}\,,
\end{equation}
which is Eq.~\eqref{eq:Tframe}. The integral runs over a fixed set of generators with $p>0$. For $f=v$ the temperature is $s/2\pi p$. On a Killing horizon, where $s=p$ and $\vartheta=\ln v$, this is $1/2\pi$, the temperature in units of the boost angle. Section~\ref{sec:firstlaw} gives the corresponding first law for the energy registered by a frame.

\section{Black holes}\label{sec:bh}

We evaluate $S_2$ in spherical collapse, in the membrane paradigm and in an extreme-mass-ratio merger.

\subsection{Collapse}\label{sec:collapse}

The simplest dynamical black hole is fed by a spherical flow of null dust. Its metric, due to Vaidya \cite{Vaidya:1951},
\begin{equation}
\diff s^2=-\Big(1-\frac{2m(V)}r\Big)\diff V^2+2\,\diff V\diff r+r^2\diff\Omega^2\,,
\end{equation}
is an exact solution for any mass function $m(V)$ of the advanced time $V$, and the null energy condition requires $\diff m/\diff V\ge0$. An apparent horizon is the outer boundary, on a slice of spacetime, of the surfaces from which outgoing light rays converge, so that the outgoing expansion vanishes on it. Here it is the sphere $r=2m(V)$, which moves out when the dust arrives. The event horizon is the outgoing light cone that settles on the final black hole, and it starts to grow before the dust arrives. The two horizons thus differ, and the collapse shows which of them $S_2$ follows.

We evaluate $S_2$ on a cut $C$ of the event horizon. On an outgoing radial generator $s=r$, and the geodesic equation gives $(2r/V')'=1$. With the affine parameter $v=2r/V'$, the null condition gives $p=r-vr'=2m$, twice the Misner--Sharp mass \cite{Misner:1964je}. The reference surface $B$ at $v=0$ is where the ingoing expansion vanishes, as on a bifurcation surface. Without matter between $B$ and $C$ the geometry there is Schwarzschild with mass $m$, whose horizon $r=2m$ the generator reaches at $v=0$. The largest area of $B$ is therefore $16\pi m^2$, and
\begin{equation}\label{eq:vaidya}
S_2=4\pi m(V)^2=\frac{A_{\rm AH}}{4}\,,
\end{equation}
with $A_{\rm AH}$ the area of the apparent horizon $r=2m(V)$ on the ingoing light cone of the cut, as found in Ref.~\cite{Koivisto:2026second}. Though $A(B)=A_{\rm AH}$, $B$ is not the apparent horizon, where the outgoing expansion vanishes. The outer entropy takes the same value in spherical symmetry \cite{Nomura:2018aus}.

\subsection{The membrane without bulk viscosity}\label{sec:membrane}

In the membrane paradigm the event horizon is a two-dimensional viscous fluid \cite{Damour:1979,Price:1986yy}. Tidal fields shear it, matter heats it, and the dissipation increases its area. The Raychaudhuri equation~\eqref{eq:ray} gives, exactly and without linearisation, with $\theta=2s'/s$,
\begin{equation}\label{eq:membrane}
\frac{\diff S_{\rm HWZ}}{\diff v}=2\pi v\oint s^2\Big[T_{\ell\ell}+\frac{\sigma^2}{8\pi}-\frac{\theta^2}{16\pi}\Big]\diff^2\Omega\,.
\end{equation}
This is the dissipation of the membrane of Damour \cite{Damour:1979}, with shear viscosity $1/16\pi$ and bulk viscosity $-1/16\pi$, at the temperature $1/2\pi$ of the boost flow $v\,\partial_v$. The negative bulk viscosity is the teleological feature of the membrane, the expansion of the horizon before matter arrives, and it is the term that enters the entropy flux of Ref.~\cite{Chakraborty:2026} with the sign opposite to that of matter and shear. For $S_2$, Eq.~\eqref{eq:second} reads
\begin{equation}\label{eq:membraneS2}
\frac{\diff S_2}{\diff v}=2\pi v\oint [p]_+\,s\,\Big[T_{\ell\ell}+\frac{\sigma^2}{8\pi}\Big]\diff^2\Omega\,.
\end{equation}
The supremum keeps the heating by matter and the tidal heating by shear, weighted by the factor $[p]_+/s=[1-v\theta/2]_+$, and removes the bulk viscosity. The dynamics is the same, but the recorded entropy is different.

\begin{figure}[t]
\centering
\includegraphics[width=0.6\textwidth]{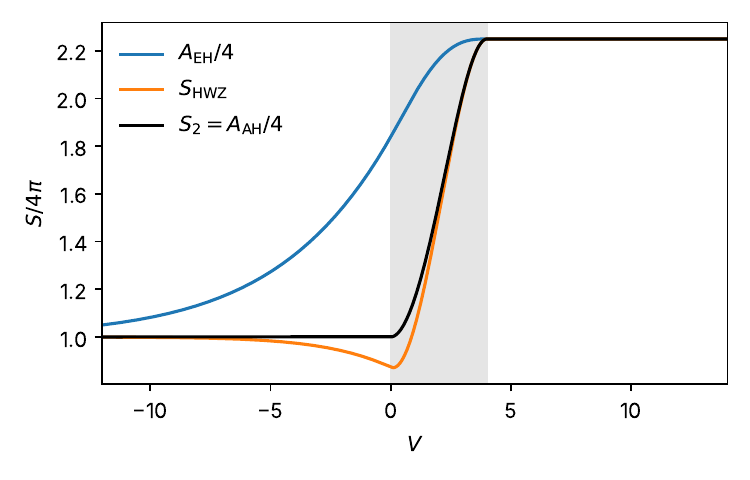}
\caption{Entropies on the event horizon of a Vaidya spacetime in which a shell of null dust (shaded) raises the mass from $1$ to $1.5$. The area anticipates the shell. $S_{\rm HWZ}$, extrapolated beyond first order, decreases before it by the negative bulk viscosity. $S_2=A_{\rm AH}/4$ changes only while matter crosses the horizon.}\label{fig:vaidya}
\end{figure}

The collapse of Sec.~\ref{sec:collapse} illustrates this. On its event horizon, with $r$ the radius and $m$ the mass at the advanced time of the cut, Eqs.~\eqref{eq:hwz} and \eqref{eq:vaidya} give
\begin{equation}\label{eq:vaidyaEH}
\frac{A_{\rm EH}}4=\pi r^2,\qquad S_2=4\pi m^2,\qquad S_{\rm HWZ}=4\pi m^2-\pi(r-2m)^2\,.
\end{equation}
The event horizon grows before a shell arrives, and $S_{\rm HWZ}$ decreases before it (Fig.~\ref{fig:vaidya}). The decrease is of second order in the strength of the shell and comes from the negative bulk viscosity in Eq.~\eqref{eq:membrane}. At this order Ref.~\cite{Hollands:2024vbe} does not claim a unique definition of the entropy.

\subsection{Mergers}

\begin{figure}[t]
\centering
\includegraphics[width=0.6\textwidth]{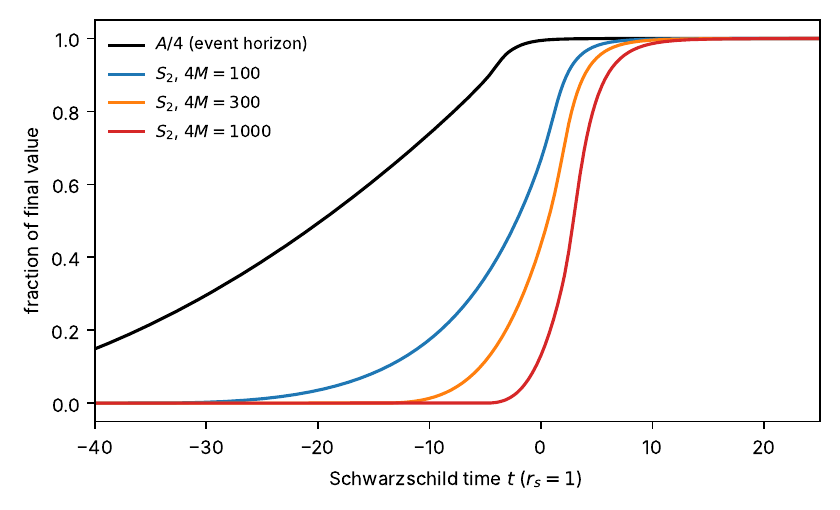}
\caption{The generators that join the event horizon of an extreme-mass-ratio merger through its caustic line, with impact parameters up to $12\,r_s$, where $r_s$ is the horizon radius of the small black hole. The area and $S_2$ are shown as fractions of their final values, against the Schwarzschild time $t$ of the small black hole. The area anticipates the merger, while $S_2$ follows the tidal focusing. Here $M$ is the mass of the large black hole, given in units of $r_s$, and $B$ lies at the affine distance $4M$ before the encounter. The curves differ only in this distance.}\label{fig:merger}
\end{figure}

The distinction between the area and $S_2$ is especially clear in an extreme-mass-ratio merger. There new generators enter the event horizon through a caustic line behind the small black hole \cite{Emparan:2016ylg}. At the caustic $s=0$ and $p=-vs'\leq0$, so the new generators carry no $S_2$, although the area of the event horizon begins to grow immediately. After the generators have joined the horizon, tidal focusing makes $p$ grow, $p'=v\Phi s$ (Sec.~\ref{sec:second}), and they contribute to $S_2$ only once $p$ is positive. On the exact event horizon of the extreme-mass-ratio geometry,\footnote{The generators are the null geodesics of the Schwarzschild geometry of the small black hole that reach future null infinity in one direction at the same retarded time. Those with impact parameter $b>2.23\,r_s$ join through the caustic line behind the hole. The deviation between neighbouring geodesics gives $s$ and $s'$, in the affine parameter normalised by $\diff t/\diff v\to1$ far from the hole. We set $v=4M+t$ at $r=2\times10^4\,r_s$ on every generator, in the notation of Fig.~\ref{fig:merger}. The cuts are surfaces of constant $t$.} with $B$ the bifurcation surface of the large black hole, $S_2$ therefore grows in a time window around the tidal encounter, whereas the area has already undergone most of its increase (Fig.~\ref{fig:merger}). This provides a nonspherical illustration of the result that $S_2$ changes through focusing by matter and shear, not through generators that join at a caustic. The growth of $S_2$ sets in later the farther $B$ lies, but in each case it follows the tidal focusing and not the earlier growth of the area. For a finite mass ratio the event horizon would have to be found numerically.

\section{The first law in different frames}\label{sec:firstlaw}

The entropy is the same in every frame, but the first law looks different because both the energy and the temperature are relative to the frame. The energy \GPR\ assigns to a frame is the Noether charge of the displacement along the frame's time leg \cite{BeltranJimenez:2021noether,Koivisto:2026grg}. On a sphere of area radius $R$ that encloses the Misner--Sharp mass $m<R/2$, a spherically symmetric frame registers the energy \cite{Koivisto:2026frames}
\begin{equation}\label{eq:sphere}
E=NR\Big(\cos\psi\cosh\lambda-\sqrt{1-2m/R}\,\cosh\chi\Big)\,,
\end{equation}
where $N$ is the rate of the clock, $\lambda$ the anisotropy of the rods, $\psi$ their rotation about the radial direction and $\chi$ the rapidity of the observers relative to those at constant $R$. The clock sets the unit of the energy, the rods supply the reference with which the sphere is compared, and the motion of the observers determines the geometric term. In the limit $N\to0$, $\chi\to\infty$ of a null time leg $E$ becomes $\oint\mathcal E\,\diff^2\Omega$ of Sec.~\ref{sec:clausius}. In the collapse $p=2m$, as shown in Sec.~\ref{sec:collapse}, so that $S_2=4\pi m^2$. With the Hawking temperature $T_H=1/8\pi m$ \cite{Hawking:1975vcx}, the variation of Eq.~\eqref{eq:sphere} is
\begin{equation}\label{eq:firstlaw}
\delta E=T\,\delta S_2+\delta W\,,\qquad T=\frac{N\cosh\chi}{\sqrt{1-2m/R}}\,T_H\,,
\end{equation}
where $\delta W$ is the work done in changing the radius of the sphere and the clocks, the rods and the motion of the frame. The heat enters through the mass alone. Its coefficient $T$ is the temperature \eqref{eq:Tframe} with $\vartheta=t/4m$, the boost angle of the Schwarzschild geometry of mass $m$. It is $T_H$ rescaled by the clock rate, the gravitational blueshift and the motion of the observers. In thermal equilibrium, a particle detector carried by a static frame, $\chi=0$, registers this temperature. We now consider the law \eqref{eq:firstlaw} in three specific frames.

\subsection{Static ideal frame}

The observers stay at constant $R$. Their clocks show proper time and their rods measure proper length, so that $N=1$ and $\lambda=\psi=\chi=0$. Between spheres whose area radii differ by $\diff R$ their radial rods count $\diff R/\sqrt{1-2m/R}$, more than in flat space. In this frame $E$ is the Brown--York energy, and Eq.~\eqref{eq:firstlaw} is the Brown--York first law \cite{Brown:1992br},
\begin{equation}\label{eq:BY}
\delta E=\frac{T_H}{\sqrt{1-2m/R}}\,\delta S_2-P\,\delta(4\pi R^2)\,,\qquad P=\frac1{8\pi R}\bigg(\frac{1-m/R}{\sqrt{1-2m/R}}-1\bigg)\,.
\end{equation}
The temperature is the Hawking temperature blueshifted to the sphere, and the work is done against the surface pressure $P$ when the sphere is moved. This frame is not canonical. Its current $t_a{}^\mu$ does not vanish, and the energy it registers varies with the radius also in vacuum.

\subsection{Falling ideal frame}

The observers fall freely from rest at infinity with ideal clocks and rods, $N=1$, $\lambda=\psi=0$ and $\cosh\chi=1/\sqrt{1-2m/R}$. They cross each sphere at the Newtonian escape speed of the mass inside, their radial rods count $\diff R$ between the spheres as in flat space, and they register no energy. Between static configurations of different mass their rapidity at the sphere differs, and the work of this change balances the heat, $T\,\delta S_2=-\delta W=\delta m/(1-2m/R)$, so that $\delta E=0$, while $S_2$ grows as in every other frame. Although its observers fall freely, this frame is not canonical either.

\subsection{Integrable canonical frame}

The Kerr--Schild frame $e^a=\diff x^a$, with $x^a$ the Kerr--Schild coordinates \cite{Kerr:1965}, is integrable and canonical. Its observers stay at constant $R$ like those of the static ideal frame, $\psi=\chi=0$, but their clocks and rods are tuned. The clocks keep the rate of a clock at infinity, $N=\sqrt{1-2m/R}$, as the clocks of navigation satellites keep the rate of clocks on the ground. The radial rods are shortened by the same factor, $e^\lambda=N$, so that they count $\diff R$ between the spheres as in flat space. The work done on the clock and on the rods cancels, and no work is done in changing the radius. So
\begin{equation}\label{eq:KSlaw}
E=m\,,\qquad \delta E=T_H\,\delta S_2\,,\qquad S_2=4\pi E^2
\end{equation}
on every sphere, with $T=T_H$. The frame remains canonical in the collapse, where it registers $E=m(V)$. Energy and entropy then change only with the flux of matter.

\section{Conclusion and outlook}\label{sec:disc}

The boost charge of the reference frame provides the geometric basis of black-hole entropy. Out of equilibrium, a dynamical entropy is inferred as a quarter of the largest area of a reference surface compatible with the data on a cut of the horizon and the null energy condition. The resulting $S_2$ obeys a nonperturbative second law and an exact Clausius relation. It records the focusing of light by matter and shear rather than the expansion of the horizon. In the spherical collapse of null dust it is a quarter of the area of the apparent horizon and does not anticipate the infall of matter.

Energy and temperature are relative to the physical reference frame. In \GPR\ both follow from the first-order action: the energy is the Noether charge of the displacement along the frame's time leg, and the temperature is the boost angle per unit time of the frame's clock, divided by $2\pi$. $S_2$ is relative to the choice of cut and reference surface, but invariant under changes of the frame. The first law for the same entropy therefore looks different in different frames, and takes its simplest form in the canonical frame.

In a causal diamond the reference surface is set by the observer's access to information \cite{Koivisto:2026second}. On a black-hole horizon one may instead infer it in each admissible history as the surface at which the ingoing expansion vanishes \cite{Engelhardt:2018kcs,Bousso:2018fou}. Under the dominant energy condition and to second order about a Schwarzschild horizon, the resulting supremum on a cut in vacuum is a quarter of the area of the apparent horizon on the ingoing light cone of the cut, also without spherical symmetry, and does not decrease. The derivation will be presented elsewhere. Whether the result holds beyond second order, and for general dynamical black holes, is open.

\section*{Acknowledgements}

This work was supported by the Estonian Research Council grants PRG2608 ``Space-Time-Matter'', CoE TK202 ``Foundations of the Universe'', TARISTU24-TK3 and TARISTU24-TK10.


\begin{thebibliography}{99}
\bibitem{Bekenstein:1973ur} J.~D.~Bekenstein, Phys.\ Rev.\ D \textbf{7}, 2333 (1973).
\bibitem{Hawking:1975vcx} S.~W.~Hawking, Commun.\ Math.\ Phys.\ \textbf{43}, 199 (1975).
\bibitem{Gibbons:1976ue} G.~W.~Gibbons and S.~W.~Hawking, Phys.\ Rev.\ D \textbf{15}, 2752 (1977).
\bibitem{Wald:1993nt} R.~M.~Wald, Phys.\ Rev.\ D \textbf{48}, R3427 (1993), arXiv:gr-qc/9307038.
\bibitem{Wald:2025} R.~M.~Wald, Gen.\ Rel.\ Grav.\ \textbf{57}, 87 (2025).
\bibitem{Hollands:2024vbe} S.~Hollands, R.~M.~Wald and V.~G.~Zhang, Phys.\ Rev.\ D \textbf{110}, 024070 (2024), arXiv:2402.00818.
\bibitem{Visser:2024pwz} M.~R.~Visser and Z.~Yan, JHEP \textbf{10}, 029 (2024), arXiv:2403.07140.
\bibitem{RignonBret:2023fjq} A.~Rignon-Bret, Phys.\ Rev.\ D \textbf{108}, 044069 (2023), arXiv:2303.07262.
\bibitem{Shajiee:2026} V.~R.~Shajiee, M.~M.~Sheikh-Jabbari and V.~Taghiloo, arXiv:2607.14289.
\bibitem{Shajiee:2026b} V.~R.~Shajiee, M.~M.~Sheikh-Jabbari and V.~Taghiloo, arXiv:2611.21730.
\bibitem{Chakraborty:2026} A.~Chakraborty, P.~K.~Das and M.~Mahato, arXiv:2610.22398.
\bibitem{Furugori:2025} H.~Furugori, K.~Nishii, D.~Yoshida and K.~Yoshimura, Phys.\ Rev.\ D \textbf{112}, 104049 (2025), arXiv:2507.14105.
\bibitem{Jia:2025} W.~Jia, Q.~Qi and C.~Gao, Phys.\ Rev.\ D \textbf{113}, 104040 (2026), arXiv:2509.05700.
\bibitem{Kong:2024} D.~Kong, Y.~Tian, H.~Zhang and J.~Zhao, Phys.\ Rev.\ D \textbf{111}, 084005 (2025), arXiv:2412.00647.
\bibitem{Ciambelli:2023mir} L.~Ciambelli, L.~Freidel and R.~G.~Leigh, JHEP \textbf{01}, 166 (2024), arXiv:2309.03932.
\bibitem{Nomura:2018aus} Y.~Nomura and G.~N.~Remmen, JHEP \textbf{08}, 063 (2018), arXiv:1805.09339.
\bibitem{Engelhardt:2018kcs} N.~Engelhardt and A.~C.~Wall, JHEP \textbf{05}, 160 (2019), arXiv:1806.01281.
\bibitem{Bousso:2018fou} R.~Bousso, Y.~Nomura and G.~N.~Remmen, Phys.\ Rev.\ D \textbf{99}, 046002 (2019), arXiv:1812.06987.
\bibitem{Hawking:1971tu} S.~W.~Hawking, Phys.\ Rev.\ Lett.\ \textbf{26}, 1344 (1971).
\bibitem{BeltranJimenez:2019esp} J.~Beltr\'an Jim\'enez, L.~Heisenberg and T.~S.~Koivisto, Universe \textbf{5}, 173 (2019), arXiv:1903.06830.
\bibitem{AguiarGomes:2023} D.~Aguiar Gomes, J.~Beltr\'an Jim\'enez and T.~S.~Koivisto, JCAP \textbf{12}, 010 (2023), arXiv:2309.08554.
\bibitem{Koivisto:2026gpr} T.~S.~Koivisto, Gen.\ Rel.\ Grav.\ \textbf{58}, 10 (2026), arXiv:2602.06509.
\bibitem{BeltranJimenez:2019gtq} J.~Beltr\'an Jim\'enez, L.~Heisenberg, D.~Iosifidis, A.~Jim\'enez-Cano and T.~S.~Koivisto, Phys.\ Lett.\ B \textbf{805}, 135422 (2020), arXiv:1909.09045.
\bibitem{BeltranJimenez:2021noether} J.~Beltr\'an Jim\'enez and T.~S.~Koivisto, Phys.\ Rev.\ D \textbf{105}, L021502 (2022), arXiv:2111.04716.
\bibitem{Koivisto:2022nar} T.~S.~Koivisto, Int.\ J.\ Geom.\ Meth.\ Mod.\ Phys.\ \textbf{19}, 2240007 (2022), arXiv:2202.11522.
\bibitem{BeltranJimenez:2019bnx} J.~Beltr\'an Jim\'enez, L.~Heisenberg and T.~S.~Koivisto, Int.\ J.\ Mod.\ Phys.\ D \textbf{28}, 1944012 (2019), arXiv:1903.12072.
\bibitem{Koivisto:2026frames} T.~S.~Koivisto, \textit{Physical reference frames in Einstein gravity}, in preparation.
\bibitem{Koivisto:2026grg} T.~S.~Koivisto, Gen.\ Rel.\ Grav.\ \textbf{58}, 103 (2026), arXiv:2610.16799.
\bibitem{Donnelly:2016auv} W.~Donnelly and L.~Freidel, JHEP \textbf{09}, 102 (2016), arXiv:1601.04744.
\bibitem{Carlip:1993sa} S.~Carlip and C.~Teitelboim, Class.\ Quant.\ Grav.\ \textbf{12}, 1699 (1995), arXiv:gr-qc/9312002.
\bibitem{Carrozza:2021gju} S.~Carrozza and P.~A.~H\"ohn, JHEP \textbf{02}, 172 (2022), arXiv:2109.06184.
\bibitem{Carrozza:2022xut} S.~Carrozza, S.~Eccles and P.~A.~H\"ohn, SciPost Phys.\ \textbf{17}, 048 (2024), arXiv:2205.00913.
\bibitem{BeltranJimenez:2024} J.~Beltr\'an Jim\'enez and T.~S.~Koivisto, Phys.\ Rev.\ D \textbf{113}, L021502 (2026), arXiv:2412.13946.
\bibitem{Koivisto:2026second} T.~S.~Koivisto, \textit{The second law of learning from the past light cone}, preprint (2026), doi:10.66977/xsci.2611.000g.
\bibitem{Harlow:2019yfa} D.~Harlow and J.-Q.~Wu, JHEP \textbf{10}, 146 (2020), arXiv:1906.08616.
\bibitem{Gomes:2022vrc} D.~Aguiar Gomes, J.~Beltr\'an Jim\'enez and T.~S.~Koivisto, Phys.\ Rev.\ D \textbf{107}, 024044 (2023), arXiv:2205.09716.
\bibitem{Bisognano:1976za} J.~J.~Bisognano and E.~H.~Wichmann, J.\ Math.\ Phys.\ \textbf{17}, 303 (1976).
\bibitem{Unruh:1976db} W.~G.~Unruh, Phys.\ Rev.\ D \textbf{14}, 870 (1976).
\bibitem{Luk:2012hi} J.~Luk and I.~Rodnianski, Commun.\ Pure Appl.\ Math.\ \textbf{68}, 511 (2015), arXiv:1209.1130.
\bibitem{Jaynes:1957zza} E.~T.~Jaynes, Phys.\ Rev.\ \textbf{106}, 620 (1957).
\bibitem{Jacobson:1995ab} T.~Jacobson, Phys.\ Rev.\ Lett.\ \textbf{75}, 1260 (1995), arXiv:gr-qc/9504004.
\bibitem{Eling:2006aw} C.~Eling, R.~Guedens and T.~Jacobson, Phys.\ Rev.\ Lett.\ \textbf{96}, 121301 (2006), arXiv:gr-qc/0602001.
\bibitem{Vaidya:1951} P.~C.~Vaidya, Proc.\ Indian Acad.\ Sci.\ A \textbf{33}, 264 (1951).
\bibitem{Misner:1964je} C.~W.~Misner and D.~H.~Sharp, Phys.\ Rev.\ \textbf{136}, B571 (1964).
\bibitem{Damour:1979} T.~Damour, Th\`ese de doctorat d'\'Etat, Universit\'e Paris VI (1979); in \textit{Proceedings of the Second Marcel Grossmann Meeting}, ed.\ R.~Ruffini (North-Holland, 1982).
\bibitem{Price:1986yy} R.~H.~Price and K.~S.~Thorne, Phys.\ Rev.\ D \textbf{33}, 915 (1986).
\bibitem{Emparan:2016ylg} R.~Emparan and M.~Mart\'inez, Class.\ Quant.\ Grav.\ \textbf{33}, 155003 (2016), arXiv:1603.00712.
\bibitem{Brown:1992br} J.~D.~Brown and J.~W.~York, Phys.\ Rev.\ D \textbf{47}, 1407 (1993), arXiv:gr-qc/9209012.
\bibitem{Kerr:1965} R.~P.~Kerr and A.~Schild, Proc.\ Symp.\ Appl.\ Math.\ \textbf{17}, 199 (1965).
\end{thebibliography}
\end{document}